\documentclass[11pt]{article}
\usepackage[margin=1in]{geometry}
\usepackage{amsmath,amssymb,amsthm,mathtools}
\usepackage[hidelinks]{hyperref}
\newtheorem{theorem}{Theorem}
\newtheorem{lemma}[theorem]{Lemma}

\newcommand{\E}{\mathbb E}
\newcommand{\Prb}{\mathbb P}
\newcommand{\Poi}{\operatorname{Poisson}}
\newcommand{\ind}{\mathbf 1}

\newcommand{\rootnode}{\epsilon}

\newcommand\blfootnote[1]{%
  \begingroup
  \renewcommand\thefootnote{}%
  \footnote{#1}%
  \addtocounter{footnote}{-1}%
  \endgroup
}

\title{Bucket Size Two Suffices for Path ORAM with Reverse-Lexicographic Eviction}
\author{Ling Ren \medskip  \\ University of Illinois Urbana-Champaign \\ renling@illinois.edu \blfootnote{ChatGPT 6.1 was used to assist with the proof and writing.}}
\date{}

\begin{document}
\maketitle

This article proves an exponential stash bound for Path ORAM~\cite{pathoram} with reverse-lexicographic eviction and bucket capacity $Z=2$, or equivalently, Ring ORAM~\cite{ringoram} with $Z=2$ and one eviction per access.
The proof follows the recent work of Chang and Au~\cite{changau} for Path ORAM.
The deterministic eviction order significantly simplifies the proof.

Since standard Path ORAM~\cite{pathoram} requires bucket size $Z\ge4$~\cite{changau}, the variant with reverse-lexicographic eviction and $Z=2$ can save up to 25\% bandwidth, even before applying Ring ORAM's
other optimizations~\cite{ringoram}.

\paragraph{Setting and main result.}
We refer readers to~\cite{pathoram,ringoram} for the detailed ORAM algorithm. We give a brief description below only to introduce notation.

The ORAM uses a complete binary tree of depth $L$ with $2^L$ leaves and has at most $N\le 2^L$ logical blocks. 
Represent each tree node, also called a bucket, by a bitstring. 
The empty string $\rootnode$ is the root.
$v0$ and $v1$ are the two children of $v$. 
The tree and stash are initially empty, with a block
created upon its first access. On an access, retrieve only the requested block, give it a fresh independent uniform leaf label, and place it in the stash. Then, perform one greedy eviction where the eviction path cycles through the leaves in reverse lexicographic (bit-reversal) order. 
Greedy eviction fetches the selected path into the stash and refills the path from leaf to root, placing as many eligible blocks as possible, but up to $Z$, at each bucket.
We remark that Ring ORAM's dummy slots and in-bucket reshuffling do not affect the stash analysis.


Fix any access sequence. Let $S$ denote the number of blocks in the stash \emph{after} this sequence of accesses and evictions.
Note that $S$ counts blocks that remain in the stash \emph{after} an eviction. The ORAM client needs additional space for the accessed block and the up to $Z(L+1)$ blocks fetched from the eviction path.

\begin{theorem}\label{thm:main}
With $Z=2$, for every integer $R\ge0$, $\displaystyle \Prb[S\ge R]\le \frac{2}{\sqrt e}\,2^{-R}.$
\end{theorem}

\paragraph{$\infty$-ORAM.}
The actual Ring ORAM algorithm removes an accessed block from its old location. This would complicate the stash analysis.
Following~\cite{ringoram}, we temporarily mark the accessed block as stale and treat it like a real block. 
A stale block is deleted during an eviction to its assigned leaf (before the path refill step). 
Temporarily keeping stale blocks can only increase stash size. 

Following prior work~\cite{pathoram,ringoram,changau}, consider an ORAM tree with infinite bucket capacity, denoted $\infty$-ORAM.
Let $Z$-ORAM denote the ORAM with bucket capacity $Z$.
Perform the same sequence of accesses and evictions on $\infty$-ORAM and $Z$-ORAM.
For each bucket $v$, let $A_v$ and $B_v$ denote the \emph{load} of $v$, i.e., the number of blocks (including stale blocks) in $v$, in $\infty$-ORAM and $Z$-ORAM, respectively. 
A block's position in $Z$-ORAM is either equal to or above (closer to the root) its position in $\infty$-ORAM. 
Let $D_v$ count blocks that live in the subtree rooted at $v$ in $\infty$-ORAM, but above $v$ in $Z$-ORAM.
Regard the stash as the parent of the root bucket. By definition, $D_\rootnode$ is the stash size of $Z$-ORAM (with stale blocks), so $S \le D_\rootnode$.
Write $x^+=\max\{x,0\}$.



\begin{lemma}\label{lem:overflow}
\begin{equation}\label{eq:overflow}
 D_v=
 \begin{cases}
  (A_v-Z)^+, & \text{if $v$ is a leaf},\\
  (A_v+D_{v0}+D_{v1}-Z)^+, & \text{otherwise}.
 \end{cases}
\end{equation}

\end{lemma}


\begin{proof}
$D_v$ captures the difference in the load of the subtree rooted at $v$ in $\infty$-ORAM and $Z$-ORAM. 
At a leaf, $D_v=A_v-B_v$, and at an internal node,
\[
D_v = D_{v0}+D_{v1} + A_v - B_v.
\]

Since $D_v \ge 0$ and $B_v \le Z$ for every $v$, it suffices to prove that $D_v > 0$ implies $B_v=Z$.
Choose a block $b$ counted by $D_v$, and consider the last eviction through $v$. 
This eviction occurred after $b$ was inserted, since $b$ reached $v$'s subtree in $\infty$-ORAM.
In $Z$-ORAM, however, that eviction left $b$ in a strict ancestor of $v$ even though $b$ was eligible for $v$. 
That eviction must have left $v$ full in $Z$-ORAM.
$v$ remains full at the end of the sequence, because accesses retain stale blocks and no subsequent eviction has visited $v$.
\end{proof}



\begin{lemma}[Internal bucket load]\label{lem:internal-load}
For every internal bucket $v$, $\E[A_v]\le1/2$.
\end{lemma}
\begin{proof}
The proof follows verbatim from~\cite[Lemma 3]{ringoram} (specialized to one eviction per access).
Let $v$ have depth $d$, and let $a<b$ be the last eviction times to its two
children (extending the periodic schedule backward to handle initialization).
Reverse lexicographic order gives $b-a=2^d$. Only blocks inserted within $(a,b]$ whose leaf labels lie below the child visited at $a$ end up in $v$.
There are at most $2^d$ such blocks, each contributing with probability
$2^{-(d+1)}$, so $\E[A_v]\le2^d\cdot2^{-(d+1)}=1/2$.
\end{proof}

\begin{lemma}[Leaf bucket load]\label{lem:leaf-load}
For every leaf bucket $v$, $\E[A_v]\le1$.
\end{lemma}
\begin{proof}
Each of the $N$ logical blocks contributes at most one to $A_v$, with probability at most $2^{-L}$.
Thus, $\E[A_v]\le N\cdot2^{-L}\le1$.
\end{proof}

\paragraph{Directional convexity.}
Write $A=(A_v)_v$, and define
$D_v(A)$ by~\eqref{eq:overflow}.
For $u>1$ and each bucket $v$, define $F_{u,v}(A)=u^{D_v(A)}$.
We omit the subscripts when they are clear from context.
The following lemma is from~\cite[Lemma~4.13]{changau}. We include its proof for completeness. 

\begin{lemma}\label{lemma:dcx}
The function $F$ is directionally convex: for all nonnegative
vectors $z,h,k$,
\begin{equation}\label{eq:dcx}
 F(z+h+k)-F(z+k)\ge F(z+h)-F(z).
\end{equation}
\end{lemma}

\begin{proof}
Fix a bucket $v$, and consider the function that takes $A$ as input and returns $A_v$.
The function is increasing
and satisfies~\eqref{eq:dcx} with equality.
Sums clearly preserve both properties.

We next show that composition with an increasing convex function $\phi$ preserves both properties.
Suppose $g$ is increasing and directionally convex.
Fix nonnegative vectors $z,h,k$. Write
\[
 a=g(z),\qquad b=g(z+k),\qquad
 \delta=g(z+h)-g(z),\qquad
 \delta'=g(z+h+k)-g(z+k).
\]
Monotonicity and directional convexity of $g$ give $ b\ge a$ and $\delta'\ge\delta\ge0$.
Therefore,
\[
 \phi(b+\delta')-\phi(b)
 \ge \phi(b+\delta)-\phi(b)
 \ge \phi(a+\delta)-\phi(a).
\]
The first inequality uses monotonicity of $\phi$;
the second uses convexity of $\phi$.
This proves directional convexity of $\phi(g(\cdot))$.
Monotonicity of $\phi(g(\cdot))$ is immediate.

In the overflow recursion, each bucket adds its own load
to its child overflows and applies the increasing convex function
$\phi(x)=(x-Z)^+$.
Induction from the leaves shows that every $D_v(A)$
is increasing and directionally convex.
Finally, applying the increasing convex function $\phi(x)=u^x$ ($u>1$) proves the directional convexity of $F(A)=u^{D_{v}(A)}$.
\end{proof}

\paragraph{Poissonization.}
A key technique of Chang and Au is to Poissonize block contributions~\cite[Lemma~4.14]{changau}. The following lemma is from their paper. We give a slightly simpler proof.

\begin{lemma}[Poissonized load]\label{lem:poisson}
Independently sample \(P_v\sim\operatorname{Poisson}(\E[A_v])\) as the load of each bucket~$v$. Write $P=(P_v)_v$.
Then, $\E[F(A)] \le \E[F(P)].$
\end{lemma}

\begin{proof}
Each inserted block $i$ contributes a random load vector $V_i$.
If the block has been deleted, $V_i$ is a zero vector;
otherwise, $V_i$ is a one-hot vector that contributes one to a single bucket.
Each $V_i$ depends only on block $i$'s independently sampled leaf label and the fixed access and eviction schedules. Thus, these load vectors are independent and
$A=\sum_i V_i$.

We first Poissonize a single $V_i$, written as $V$ for simplicity.  
Let $p_v$ be the probability that $V$ contributes to bucket $v$.
Replace $V$ by a vector $W$ that contributes $W_v\sim\Poi(p_v)$ to each bucket $v$ independent.
We now show that replacing $V$ with $W$ cannot decrease $\E[F(\cdot)]$. 

Fix a nonnegative background load vector $z$.
Let $e_v$ denote the binary one-hot vector with one unit at bucket $v$ and zero elsewhere. 
For the original contribution $V$, $F(z+V)-F(z)$ is zero if $V=0$, and is $\Delta_v=F(z+e_v)-F(z)$
if $V=e_v$. Thus,
\[
 \E[F(z+V)] = F(z)+\sum_v p_v\Delta_v.
\]

For any realization of $W$, add $W_v$ units
of load to each bucket $v$, one unit at a time.
Whenever a unit is added to bucket $v$, directional convexity implies that $F$ increases by at least $\Delta_v$, because the background consists of $z$ plus the units already added.
Summing these gives
\[
 F(z+W)\ge F(z)+\sum_v W_v\Delta_v.
\]
Since $z$ and the $\Delta_v$ are fixed, taking expectations yields
\[\E[F(z+W)] \ge F(z)+\sum_v \E[W_v]\Delta_v =F(z)+\sum_v p_v\Delta_v =\E[F(z+V)].\]

Poissonize the contributions of all blocks one at a time.
Since the replacements for different blocks are independent, their total contributions produce independent Poisson bucket loads.
This process also preserves the expected load at every bucket, so the resulting load vector has the distribution of $P$.
At each step, the other contributions form an independent background. Applying the single-block comparison repeatedly establishes that the expectation of $F$ cannot decrease. 
This completes the proof that $\E[F(A)]\le \E[F(P)].$
\end{proof}

\paragraph{Recursive moment bound.}
Deterministic eviction avoids the second randomization step of \cite{changau}, and also simplifies the recursive exponential-moment calculations.

\begin{lemma}\label{lem:moment}
For $Z=2$, $\E[2^{D_{\rootnode}(P)}]\le 2 / \sqrt e$.
\end{lemma}

\begin{proof}
Let $r=2/\sqrt e$.
We prove $\E[2^{D_v(P)}] \le r$
for all $v$ by induction from the leaves to the root.

For $X\sim\Poi(\lambda)$, the Poisson moment-generating function gives
$\E[e^{sX}]=\exp\!\bigl(\lambda(e^s-1)\bigr)$.
For $G\sim\Poi(1/2)$ and $H\sim\Poi(1)$, taking $e^s=2$ yields
$\E[2^G]=\sqrt e$ and $\E[2^H]=e$.

For every nonnegative integer $t$,
\[
 2^{(t-2)^+}
 =2^{t-2}+\frac34\ind\{t=0\}+\frac12\ind\{t=1\}.
\]

For a leaf bucket $v$, its load is Poisson with mean at most one.
Replacing it with an independent $H\sim\Poi(1)$ can only increase the moment. 
As $\Prb[H=0]=\Prb[H=1]=e^{-1}$, we have
\[
 \E[2^{D_v(P)}] \le \E[2^{(H-2)^+}]
 =\E[2^{H-2}]+\frac34\Prb[H=0]+\frac12\Prb[H=1] =\frac e4+\frac5{4e}<\frac2{\sqrt e}=r.
\]

For an internal bucket $v$, its two child overflows depend on disjoint sets of independent Poisson bucket loads, so they are independent of each other, and independent from $P_v$.
$P_v$ is Poisson with mean at most one half, so replacing it with an independent $G\sim\Poi(1/2)$ can only increase the moment. 
Write $Y=D_{v0}(P)+D_{v1}(P)$.
\[
 \E[2^{D_v(P)}] \le \E[2^{(G+Y-2)^+}]
 =\E[2^{G+Y-2}]
  +\frac34\Prb[G+Y=0]
  +\frac12\Prb[G+Y=1].
\]

By independence and the inductive hypothesis,
\[
 \E[2^{G+Y-2}]
 =\frac14\,\E[2^G]\,
   \E[2^{D_{v0}(P)}]\,
   \E[2^{D_{v1}(P)}]
 \le \frac{\sqrt e}{4}r^2.
\]

Write $g_i=\Prb[G=i]$ and $y_i=\Prb[Y=i]$ for $i=0,1$.
$g_0=e^{-1/2}$ and $g_1=\frac12e^{-1/2}$.
By independence and nonnegativity of $G$ and $Y$, 
\[ \frac34\Prb[G+Y=0]+\frac12\Prb[G+Y=1] =\frac34g_0y_0+\frac12(g_1y_0+g_0y_1) 
=\frac1{\sqrt e}\left(y_0+\frac12y_1\right)
\le\frac1{\sqrt e}.\]

This completes the inductive step as
\[
\E[2^{D_v(P)}] \le\frac{\sqrt e}{4} r^2+\frac1{\sqrt e}  = \frac2{\sqrt e} = r. \qedhere
\]
\end{proof}

\begin{proof}[\textbf{Proof of Theorem~\ref{thm:main}}]
Combining $S\le D_{\rootnode}(A)$, Lemma~\ref{lem:poisson}, and Lemma~\ref{lem:moment} gives
\(
 \E[2^{S}]
 \le \E[2^{D_{\rootnode}(A)}]
 \le \E[2^{D_{\rootnode}(P)}]
 \le \frac2{\sqrt e}.
\)
By Markov's inequality,
\[
 \Prb[S\ge R]
 =\Prb[2^{S}\ge2^R]
 \le\frac{\E[2^{S}]}{2^R}
 \le\frac{2}{\sqrt e}\,2^{-R}. \qedhere
\]
\end{proof}


\end{document}